\documentclass[11pt,letterpaper]{article}
\usepackage[margin=1in]{geometry}
\usepackage[T1]{fontenc}
\usepackage{lmodern,microtype}
\usepackage{amsmath,amssymb,array,booktabs,graphicx,setspace,xcolor}
\usepackage[round,authoryear]{natbib}
\bibpunct{(}{)}{;}{a}{}{,}
\usepackage{hyperref}
\usepackage{cleveref}
\usepackage{threeparttable}
\newsavebox{\tablebox}
\defcitealias{baaibgebase15}{BAAI, 2023}

\newcommand{\GitHubURL}{%
    https://github.com/Odysseus11111/fading-authorship-signals%
}

\newcommand{\GitHubLink}{%
    \expandafter\url\expandafter{\GitHubURL}%
}

\usepackage{xspace}

\DeclareRobustCommand{\suppref}{%
    \href{\GitHubURL}{supplementary material}\xspace
}

\title{\bfseries Fading Fingerprints: The Weakening Authorship Signal in Scientific Writing}
\author{Ruping Zhang\thanks{Joint first authors.}\qquad
    Fangyuan Lin\footnotemark[1]\thanks{Department of Statistics, Columbia University, New York, NY.}}

\date{}
\hypersetup{pdftitle={Fading Fingerprints: The Weakening Authorship Signal in Scientific Writing}}
\hypersetup{pdfauthor={Ruping Zhang and Fangyuan Lin}}

\begin{document}
\maketitle
\begin{abstract}
How much does writing reveal about its author, and are those signatures fading in the age of artificial intelligence? Even a simple model based on word frequencies can correctly identify the reporter behind most historical Reuters stories. For scientific papers, both existing methods and our proposed Bayesian model that combines patterns of word use with similarities in research content found that writing style became less informative for identifying credited coauthors in more recent papers. This decline appears across four leading conferences and different authorship identification models. The longer historical record from NeurIPS shows that author recognition had already weakened before the rise of large language models. Despite this decline, combining lexical and semantic signals improved identification, though identifying authors in more recent writing remained equally challenging across different methods. Perhaps unsurprisingly, recognition proved more resilient in some settings, with suggestive evidence of smaller declines in identification accuracy among researchers with longer publication histories. Together, these findings reveal a detectable but changing imprint
of authorship in scientific writing. Beyond their implications for
anonymous peer review, they raise a broader question: which aspects of scientific writing continue to distinguish one researcher from another?
\end{abstract}

\section{Introduction: What does writing reveal about its author?}\label{sec:intro}
Researchers often return to the same questions, use familiar technical
terms, and develop characteristic ways of explaining their ideas. These
habits leave clues to authorship. Word frequencies helped identify the
authors of the disputed \emph{Federalist Papers}
\citep{mosteller1963inference}, and similar clues can reveal a byline
even after names and contact details have been removed
\citep{puig2016unified}. In science, researchers have identified authors
from citations, abstracts, and full papers
\citep{hill2003myth,caragea2019myth,bauersfeld2023cracking}. The
vocabulary and syntax of scientific abstracts have also shifted since
AI writing assistants became widely available
\citep{liang2025quantifying,kobak2025delving,hubarava2026accelerated}. An expression that spreads across a field may help date a paper while
offering little help in recognizing its authors. We ask whether credited coauthors have become harder to identify
from their published work.

AI-assisted editing raises a related question. Statistical watermarks
embed recognizable patterns in text generated by a language model
\citep{kirchenbauer2023watermark,dathathri2024scalable}. Researchers
have studied how reliably these patterns can be detected
\citep{li2025statistical}, including after a person edits the text
\citep{li2026robust}. When a researcher drafts an abstract and a
language model edits it, how much can the revised text still tell us
about the researcher?

Studies of human and model-generated writing suggest that the answer
depends in part on what makes a writer recognizable. Model-generated
news articles tend to use a narrower vocabulary than human-written
articles \citep{munoz2024contrasting}, and language models can make
different writers' prose more alike when they edit it
\citep{sourati2026shrinking}. 
In experiments with extensive AI
rewriting, \citet{malik2026assistant} experimentally found that attribution accuracy
fell substantially for personal blogs and workplace emails. They found that the decline was smaller for news articles, where the subjects reporters covered remained useful clues to their identities. Scientific papers may carry similar clues: even when the wording changes, the research question itself may point to a particular team.

We begin by illustrating how much a few hundred words can
reveal about their author. Given 50 candidate reporters, a
simple Bayesian model based on word frequencies correctly
identified the reporter behind 80.7\% of historical Reuters
news stories on its first guess. Scientific authorship is more
difficult to interpret. A paper often has several authors,
and recognizing a coauthor may reflect familiarity with the
team's research interests as much as with any individual's
writing habits.

Our first evidence of a decline comes from papers published
at the annual meeting of the Association for Computational
Linguistics (ACL). Given one credited coauthor and 99
nonauthors, a model using the full paper and its bibliography
ranked the coauthor among its ten best guesses 67.7\% of the
time in 2020--22 and 57.1\% in 2024--25. Using only the
abstract made identification considerably harder, yet the
decline was almost identical: 10.7 percentage points compared
with 10.6 for the full paper and bibliography.

We then examine 22,485 papers published at ACL, ICLR, ICML,
and NeurIPS. Across all four conferences, both a Bayesian
word-count model and a neural network became less accurate
at distinguishing a credited coauthor from a researcher
working on a similar topic. The decline persists across
different identification methods, lengths of text, and
choices of competing researchers. The longer
historical record at NeurIPS suggests that identification accuracy had already begun to decline before the public release of ChatGPT
and fell further afterward(\cref{sec:time_and_conference}). The size of the decline also varied. Recognition
remained more stable in some editorial settings, and researchers
with longer publication histories showed {smaller estimated declines in identification accuracy}.

Finally, in \cref{sec:model}, we propose a Bayesian model that combines patterns of word use with information about research
content and this approach improved identification, but identifying authors in recent publications remained challenging for both existing methods and this proposed model.

\section{A few hundred words can well reveal a Reuters reporter}\label{sec:reuters}

The Reuters-50-50 archive contains 100 business news stories for each of 50 reporters from 1996--97 \citep{uci,lewis2004rcv1}. We randomly split each reporter’s stories into two equal halves for training and testing. We removed reporters’ names, signatures, and contact details from the stories. For each of the 2,500 test stories, each model ranked the 50 candidate reporters by how likely they were to have written it. Random guessing would yield an accuracy of 2\%. These stories are a few hundred words long and the median test story contained 509 words.

The Bayesian word model \citep{puig2016unified} treats each
reporter as having a characteristic distribution over words.
Let $c_{aw}$ count occurrences of word $w$ in reporter $a$'s
training stories, and let $x_w$ count its occurrences in the
test story. We place a Dirichlet prior with parameters
$\vec \alpha=(\alpha_w)_w$ on each reporter's word probabilities,
with $\vec \alpha$ reflecting word frequencies across all training stories.
After observing the training stories, the posterior word frequency vector of author $a$ is
$\operatorname{Dirichlet}(\vec \alpha+\vec c_a)$. Integrating over these
word probabilities gives the candidate score $s(a;x)$ of author $a$ and article $x$
\[
  s(a;x)
  :=\log\frac{B(\vec \alpha+\vec c_a+ \vec x)}{B(\vec \alpha+\vec c_a)},
  \qquad
  B(\vec u):=\frac{\prod_w\Gamma(u_w)}
             {\Gamma(\sum_w u_w)}.
\]
The model then can rank reporters by this score, which measures how
well their previous word use predicts the test story.

\begin{table}[!htbp]\centering\singlespacing\small
\caption{\textbf{Reporter identification on Reuters-50.} All rows except DistilBERT use our common training and test
stories, text-cleaning procedures, and 50 candidate reporters.
The DistilBERT result is reported by
\citet{bauersfeld2023cracking} for a 50/50 train/test split.
``Accuracy'' measures whether the highest-ranked reporter is
correct; ``Within ten guesses'' measures whether the correct
reporter appears among the ten highest-ranked names.
MLP denotes a feedforward neural network.
See \suppref for experiment details.
A dash indicates an unreported result.}
\label{tab:reuters_models}
\begin{lrbox}{\tablebox}
\begin{tabular}{@{}lrr@{}}
\toprule
Model & Accuracy & Within ten guesses\\
\midrule
\citep{madigan2005bayesian}
  & 81.7\% & 99.5\%\\
Bayesian word counts \citep{puig2016unified}
  & 80.7\% & 98.8\%\\
  DistilBERT \citep{bauersfeld2023cracking}
  & 66.5\% & ---\\
Word MLP, one hidden layer (\suppref)
  & 81.4\% & 98.8\%\\
Word MLP, two hidden layers (\suppref)
  & 80.3\% & 98.0\%\\
  Bayesian evidence combination (ours) & 86.8\% & 99.6\%\\
\midrule
Uniform guessing & 2.0\% & 20.0\%\\
\bottomrule
\end{tabular}
\end{lrbox}
\ifdim\wd\tablebox>\linewidth
  \resizebox{\linewidth}{!}{\usebox{\tablebox}}
\else
  \usebox{\tablebox}
\fi
\end{table}

Bayesian word counts \citep{puig2016unified} alone correctly identified the reporter in 2,018 of 2,500 test stories (80.7\%). Word logistic regression \citep{madigan2005bayesian} and a one-layer neural network (see \suppref) offered modest improvements, correctly identifying 24 and 17 additional stories, respectively. The deeper network was similarly accurate. These more elaborate word-based models added little first-guess accuracy. To check whether this accuracy depended on near-duplicate content, we removed test stories that closely resembled a training story. The Bayesian word-count model still correctly identified 1,705 of the remaining 2,186 stories (78.0\%). \suppref reports the full model comparison and the procedure for identifying near-duplicates. The Reuters adaptation of Bayesian evidence combination correctly identified the reporter in
2,171 of the same 2,500 test stories (86.8\%) and placed the
correct reporter within ten guesses for 2,490 stories (99.6\%). See \hyperref[app:S11e]{Reuters adaptation appendix (\suppref)} for details.

These news stories were published in 1996--97, way before modern generative-AI writing tools, Each story is credited to a single reporter, making Reuters a more direct test of individual authorship identification than scientific papers with multiple coauthors. Editors may, however, have influenced the published text.

These results show that news articles contain strong clues to a reporter's identity, reflecting both writing habits and the subjects they cover. We next ask how much authorship information remains in scientific papers, where shared topics and collaborative writing make individual contributions harder to distinguish.

\section{Scientific authors are becoming harder to identify: Evidence from ACL}
\label{sec:authorship-decline}

Scientific papers offer several clues to their authors, including recurring words and phrases, research topics, and references to earlier work. As a starting point, we examine these clues with 3,748 papers published at the annual meeting of the Association for Computational Linguistics (ACL) from 2020 through 2025. For each year, we trained the model on the preceding three years' papers. Candidate authors were researchers with at least two publications during that training period.

We initially use the first 80 words of each abstract as a computationally inexpensive way to assess how much information about authorship can be recovered from a short passage. Restricting the analysis to a fixed number of words also controls for differences in abstract length across publication years. To examine whether additional text improves author identification, we repeat the analysis using complete abstracts and full papers with bibliographies, keeping the test papers
and candidate authors unchanged. The \suppref{} provides details on data preparation, training, and evaluation.

We begin with a text-similarity baseline that we implement using TF--IDF representations and cosine similarity. It ranks candidate authors by comparing each paper's vocabulary and bibliography with those of their previous publications (\suppref). We used papers published at ACL in 2019 as a validation set to determine the relative importance of different parts of a paper. We then held those weights fixed and evaluated the model on papers published at ACL from 2020 through 2025. To assess whether the rest of the paper helps identify its authors, we compared this model with a version using only abstracts, keeping the test papers and candidate authors the same. \suppref provides the data preparation, training, and evaluation details.

\begin{figure}[!htbp]\centering\singlespacing
\includegraphics[clip,width=\linewidth]{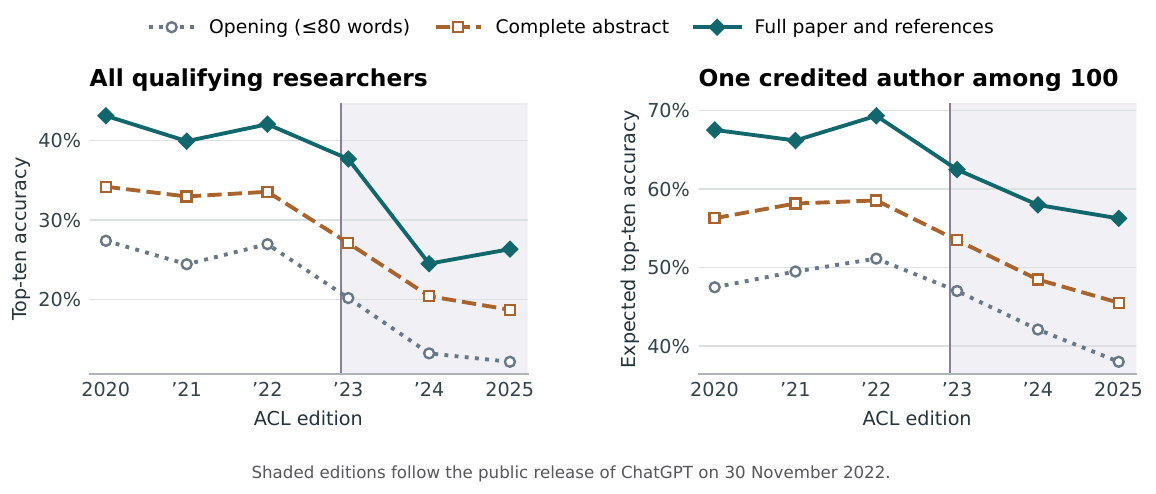}
\caption{\textbf{Author identification declines over time at ACL.}
Success means identifying a coauthor within ten guesses.
Left: all eligible researchers (789 in 2020, 2,193 in 2025).
Right: lists of one coauthor and 99 nonauthors, averaged over possible lists (random selection succeeds 10\% of the time.).
Supplement \hyperref[app:S5c]{S5c} gives evaluation details.}
\label{fig:aclrolling}
\end{figure}

Figure~\ref{fig:aclrolling} shows how author identification changed over time under two search settings. In the left panel, the model searches among all eligible researchers, and a search is called successful if any coauthor appears among the ten highest-ranked candidates. Using full papers and bibliographies, this occurred for 41.7\% of papers in 2020--22 and 25.6\% in 2024--25. These percentages are calculated across all papers in each period. However, the candidate pool grew from 789 researchers in 2020 to 2,193 in 2025, making later searches harder. The right panel of \cref{fig:aclrolling} holds the candidate list at 100 names: one eligible coauthor and 99 nonauthors. Using the model's rankings, we calculated how often the true author would appear among the ten highest-ranked candidates across possible lists of 99 nonauthors. Averaging annual success rates, identification fell from 67.7\% in 2020--22 to 57.1\% in 2024--25, a decline of 10.6 percentage points (an approximate 95\% bootstrap interval is 6.7--14.4). 

\begin{table}[!htbp]
\centering
\singlespacing
\caption{\textbf{Probability of identifying an ACL coauthor within ten guesses.} Each candidate list contains one true author and 99 nonauthors. Results average over possible candidate lists and give each publication year equal weight within its period. The two periods contain 1,388 and 1,622 papers, respectively. We exclude 2023 as a transition year following the release of ChatGPT.}
\label{tab:acl_summary}
\begin{tabular}{@{}lrrr@{}}
\toprule
Text available & 2020--2022 & 2024--2025 & Change (pp) \\
\midrule
First 80 words of abstract  & 49.4\% & 40.1\% & $-9.3$ \\
Complete abstract           & 57.7\% & 47.0\% & $-10.7$ \\
Full paper and bibliography  & 67.7\% & 57.1\% & $-10.6$ \\
\addlinespace
Random-guessing benchmark    & 10.0\% & 10.0\% & --- \\
\bottomrule
\end{tabular}
\end{table}
As Table~\ref{tab:acl_summary} shows, identification accuracy improves substantially as more text becomes available. Nevertheless, the estimated decline remains remarkably consistent across all three settings, ranging from 9.3 to
10.7 percentage points. By 2024--2025, the model using the full paper and bibliography performs about as well as the model using only the complete abstract did in 2020--2022. Note that identification accuracy remains well above the 10\% chance rate in all three settings.

A separate experiment using NeurIPS abstracts showed a similar decline. We repeatedly selected 100 candidate researchers and used two abstracts per author as training data. The correct author appeared among the model's ten highest-ranked candidates in 48.3\% of trials in 2019--22 and 40.3\% in 2024--25, compared with 10\% for random guessing. See (\suppref) for details about the experiment.

These findings motivate a broader question: how consistently does author recognition decline across conferences and methods? We next examine four leading conferences using a common evaluation protocol, comparing multiple models and tracing recognition over a longer historical period.

\section{A statistical analysis of declining authorship identification accuracy overtime across conferences}\label{sec:time_and_conference}

Is the decline in author identification accuracy specific to ACL, or does it reflect a broader change in scientific writing? To investigate, we extend our analysis to four major conferences and
six prediction models. We also examine historical data from NeurIPS to determine whether the decline coincided with the public release of ChatGPT or was already underway in earlier years.

\subsection{How accuracy changed across four conferences}
 Across ACL, ICLR, ICML, and NeurIPS, 42,109 papers had abstracts of at least 80 words in 2019–22 and 2024–25. Of these, 22,485 qualified for our comparison. Both the coauthor and the nonauthor had two other papers at the same conference, matched by publication year. To assess the strength of the authorship signal, we examine how reliably each model can distinguish a credited coauthor from a researcher (a non-author). To make identification more difficult, we randomly sample
ten eligible nonauthors and select the researcher whose paper titles have the highest cosine similarity to the paper's title (see \suppref). Our primary interest here is how identification accuracy
changes over time. As Table~\ref{tab:acl_summary} shows, although access to full papers substantially improves identification accuracy at ACL, the estimated decline over time is nearly identical to that obtained using abstracts alone. We therefore focus on abstracts to facilitate consistent
comparisons across conferences and publication years. 

To characterize each candidate author's writing style, we select two reference papers they published at the same conference in the year under study or either of the preceding two years. To ensure that neither candidate benefits from having more recent publications, we select reference papers from the same pair of publication years for both candidates. We use separate sets of papers to construct author profiles, train the neural network, and evaluate prediction accuracy (see the \suppref{} for details).

We begin by examining how the identification accuracy of two prediction models changes over time. One compares word counts using a Bayesian model, and the other uses a two-layer neural
network (MLP) to combine measures of textual similarity. To control for differences in abstract length across conferences and publication years, we initially restrict both models to the
first 80 words of each abstract. Our findings are robust to using the first 40 words, the final 80 words, or the complete abstract (see the \suppref{} for details).

\begin{figure}[!htbp]
\centering
\includegraphics[clip,width=\linewidth]{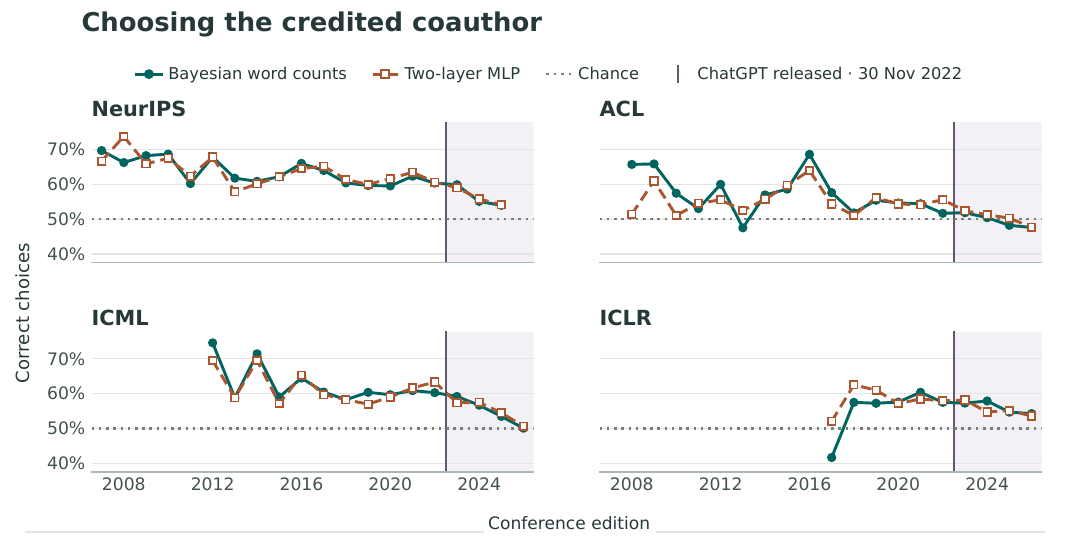}
\caption{\textbf{Annual author identification accuracy across
four scientific conferences.} Each point represents the percentage of papers for which the model correctly distinguishes a credited coauthor from a competing researcher using the first 80 words of
each abstract. The dotted line represents the 50\% accuracy for random guessing. See the \suppref{} for methodological details.}
\label{fig:years}
\end{figure}

Figure~\ref{fig:years} presents the annual coauthor identification accuracy of both models across the four conferences. To quantify the recent decline, we compared average annual accuracy in 2019--2022 and 2024--2025. Some conferences had submission deadlines for their 2023 editions before the public release of ChatGPT on November 30,
2022, while others had deadlines afterward \citep{chatgpt}. We therefore treat 2023 as a transition year, including it in Figure~\ref{fig:years} but excluding it from both period averages.When computing the average identification accuracy for each
period, we assign equal weight to each  conference edition to prevent years with more papers from disproportionately influencing the results.

As shown in Figure~\ref{fig:years}, both models exhibit lower average coauthor identification accuracy across all four
conferences following the release of ChatGPT. For each conference and model, we construct 95\% confidence intervals (CIs) using bootstrap, resampling researchers rather than individual papers to account for potential correlations among predictions for the same researcher (see \suppref{}). The largest estimated declines occur at NeurIPS, where
identification accuracy falls by 5.94 percentage points
(95\% CI $[3.79,8.05]$) for the Bayesian word-count model
and 6.43 percentage points (95\% CI $[4.27,8.56]$) for the
neural network. At ICLR, the corresponding declines are
1.89 percentage points (95\% CI $[-1.79,5.58]$) and 3.72 percentage points (95\% CI $[0.02,7.41]$), respectively. Although the evidence of a decline is weaker for the Bayesian word-count model at ICLR, all eight estimates point to a
weakening authorship signal. Averaged equally across the four conferences, the estimated decline is 4.4 percentage points for the Bayesian word-count model and 4.7 percentage
points for the neural network.

\subsection{Does the decline persist across prediction models?}

Different prediction models capture different aspects of scientific writing, from individual word choices to recurring research topics. A decline in the distinctiveness of authors' writing styles, for instance, may have less influence on models that rely primarily on research content. To examine whether the decline in identification accuracy persists across these different approaches, we evaluate six prediction models on the same papers and candidate pairs. To assess whether our findings depend on the amount of text available, we repeat the analysis using the complete abstracts of both the paper under consideration and the reference papers. For each prediction model and text length, let $\widehat{\Delta}_v$ denote the estimated change in identification accuracy at conference $v$, measured in percentage points from 2019--2022 to 2024--2025. Giving each conference equal weight, we estimate the overall change as
\[
    \widehat{\Delta}
    = \frac{1}{4}\sum_{v=1}^{4}\widehat{\Delta}_v.
\]
We construct an approximate marginal 95\% confidence
interval for each such estimate as
\begin{equation}
    \widehat{\Delta}
    \;\pm\;
    \frac{1}{4}\sum_{v=1}^{4}
    t_{G_v-1,\,1-\alpha/8}
    \widehat{\mathrm{SE}}_v,
    \qquad \alpha=0.05,
    \label{eq:marginal_ci}
\end{equation}
where $G_v$ is the number of distinct credited coauthors selected for evaluation at conference $v$, $\widehat{\mathrm{SE}}_v$ is the corresponding author-clustered standard error (i.e., treating researchers rather than individual papers as the units of resampling), and $t_{\nu,p}$ denotes
the $p$th quantile of Student's $t$ distribution with
$\nu$ degrees of freedom.

This construction allows predictions associated with the same researcher to be correlated and assumes independence across researchers within each conference. Since researchers may publish at multiple conferences, we avoid assuming independence across conferences by applying a Bonferroni correction to the
four conference-specific intervals and averaging their endpoints. Consequently, the reported intervals may be conservative (i.e. too wide). Accounting explicitly for the dependence across conferences could yield narrower intervals at the same nominal confidence level.

\begin{figure}[!htbp]
\centering
\includegraphics[clip,width=.79\linewidth]{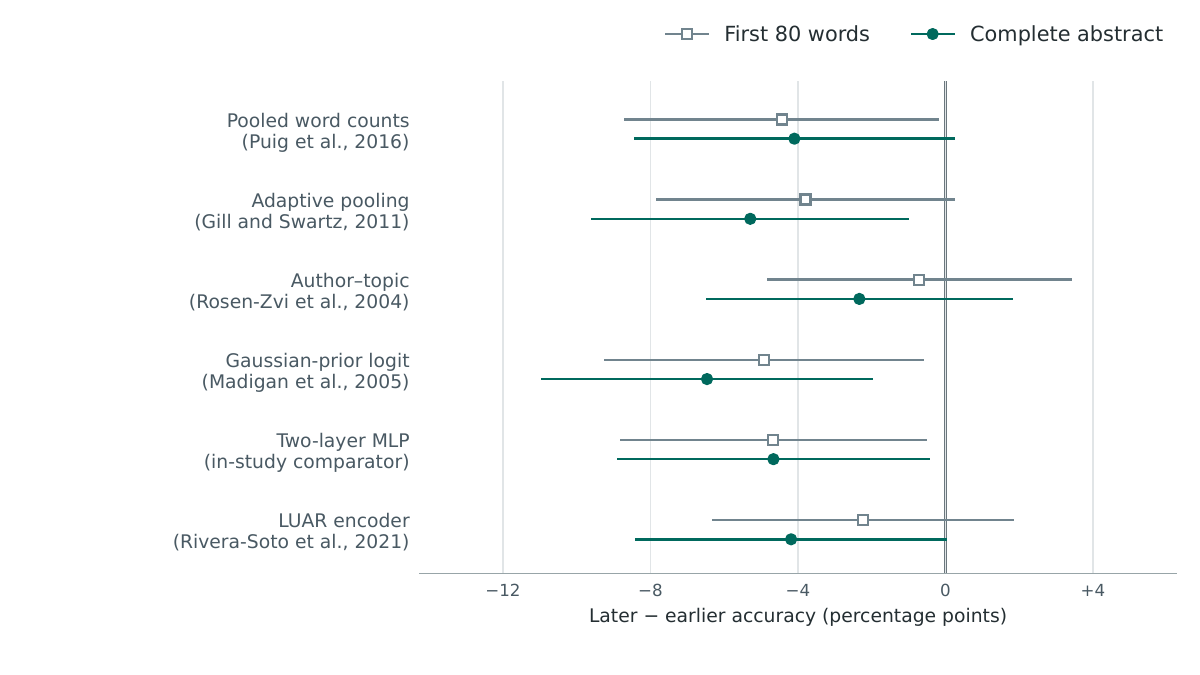}
\caption{\textbf{Changes in coauthor identification accuracy across six prediction models.} Each point represents the estimated change in identification accuracy from 2019--2022
to 2024--2025, measured in percentage points and averaged equally across the four conferences. Negative values indicate a decline in accuracy. Horizontal bars represent approximate
marginal 95\% confidence intervals constructed as in Equation~\eqref{eq:marginal_ci}.} 
\label{fig:matched_models}
\end{figure}

As \cref{fig:matched_models} shows, all six models exhibit
lower average identification accuracy in 2024--2025 than
in 2019--2022, regardless of whether we use complete
abstracts or only their first 80 words. Using complete
abstracts improves the neural network's identification
accuracy by approximately five percentage points in both
periods, while the estimated decline remains nearly
unchanged at 4.67 percentage points (see the \suppref{}).

All twelve estimates point to a decline in identification accuracy, with six of the twelve marginal 95\% confidence intervals excluding zero. When we additionally adjust for all twelve comparisons using the Bonferroni correction, only the confidence interval for Bayesian logistic regression using complete abstracts excludes zero. This additional adjustment may be particularly conservative because the models are evaluated on the same papers and candidate pairs. Taken together, the results suggest a
weakening authorship signal across different prediction methods, although the magnitude of the decline remains somewhat uncertain.

\subsection{How far back does the decline extend?}

Historical data from NeurIPS allow us to examine changes in author identification accuracy over nearly two decades. In 2007--2010, the earliest four conference editions considered, both models correctly identified the credited coauthor in approximately two-thirds of cases.
By 2024--2025, identification accuracy had fallen to around
55\% for both models, only five percentage points above random
guessing (Table~\ref{tab:long_history}).

\begin{table}[!htbp]
\centering
\caption{\textbf{Coauthor identification at NeurIPS.} Accuracy
averages annual percentages with equal weight for each edition.
Both models use the same two candidates and the first 80 words of
each abstract.}
\label{tab:long_history}
\begin{tabular}{@{}lrrr@{}}
\toprule
Period & Papers & Word counts & Neural network\\
\midrule
2007--2010 & 281 & 68.2\% & 68.4\%\\
2019--2022 & 4,515 & 60.5\% & 61.4\%\\
2024--2025 & 6,022 & 54.5\% & 55.0\%\\
\bottomrule
\end{tabular}
\end{table}

Between 2007--2010 and 2024--2025, identification accuracy declined by 13.68 percentage points for the Bayesian word-count model (simultaneous 95\% CI $[5.18,22.18]$) and 13.45 percentage points for the neural network (simultaneous 95\% CI $[4.88,22.03]$). These intervals
account for the four comparisons arising from the two models and the two subsequent periods, each compared
with 2007--2010. Although the evidence for the earlier decline is less conclusive, both models were already less accurate in 2019--2022 than in 2007--2010, suggesting that the weakening authorship signal may predate the public release of ChatGPT (see \suppref{}).

\subsection{Does the decline depend on which researchers we compare?}

Our selection procedure deliberately makes
identification difficult by choosing the nonauthor with the highest title similarity to the paper under consideration. To examine whether this choice influences the observed decline, we repeat the analysis with a randomly selected nonauthor. Although both models achieve higher accuracy under random selection, accuracy still declines from 67.1\% to 63.2\% for the Bayesian model and from 66.4\% to 62.3\% for the neural network between the two periods (see the \suppref{} for details).

A related question is whether the observed decline reflects changes in who publishes at these conferences. We therefore restrict our analysis to researchers represented in both
periods at the same conference, yielding 1,307 researcher--conference pairs covering 10,820 papers. Within this group, identification accuracy declines by an estimated 4.6 percentage points for the Bayesian model (simultaneous 95\% CI $[-2.48,11.58]$) and 5.4 percentage points for the neural network (simultaneous 95\% CI $[-1.30,12.16]$). Note that these CIs are potentially too conservative, as discussed previously. Although these estimates may be less precise, they are comparable in magnitude to those obtained from the full sample (see Appendix~B.5 of
the \suppref{}).


So far, we have seen that author identification accuracy has declined across different conferences, models, and choices of competing authors. Could we recover some of the lost accuracy by making better use of the information available in a paper? In the next section, we propose a model that combines several sources of evidence and ask whether the decline persists even when identification improves.

\section{Does the decline persist with a more accurate identification model?}
\label{sec:model}

Two researchers who study the same problem may use much of the same
technical vocabulary \citep{wang2022deep}. A researcher who moves to a new field may keep
familiar turns of phrase even as the vocabulary changes. In the first case, writing habits may help distinguish researchers who share a topic. In the second, those habits may help us recognize a researcher across
topics. We therefore develop a Bayesian model that combines several sources of evidence about authorship. We ask whether combining these sources
improves identification accuracy and, if so, whether the decline documented in the preceding sections persists.

\subsection{What can we learn from a candidate author's other publications?}

For each paper $q$, we consider a set $C_q$ of 100 candidate
authors, consisting of one credited coauthor and 99 nonauthors.
To give each candidate author the same number of reference papers,
we use exactly two publications per researcher,
$R_a=\{r_{a1},r_{a2}\}$, drawn from the same conference edition
as $q$ or either of the two preceding editions. We denote the
collection of all reference papers by
$R_q=\{R_a:a\in C_q\}$.

We compare the text of each paper $q$ with the two reference
papers of each candidate author in three ways. First, we measure
\emph{lexical similarity} by examining how often the papers share
words, phrases, and character sequences. Second, we assess
\emph{predictive fit} by measuring how well statistical models
fitted to the two reference papers predict the text of $q$.
Third, we measure \emph{semantic similarity} to capture similarities
in research content that may persist even when the papers use
different terminology.

In addition to these three measures of similarity, we record the lengths of the two reference papers, their similarity to each other, and selected parameters of the fitted statistical models. Together, these comparisons yield 166 scores for each
candidate author and 69 additional measurements, giving a total
of 235 features for each paper--author pair. Since our task is to distinguish among the 100 candidate authors, we express each feature relative to its average across the group. For example, a high degree of vocabulary overlap tells us little about authorship if nearly every researcher on the list uses the
same vocabulary.

Let $x_{qaj}$ denote the value of feature $j$ for paper $q$ and
candidate author $a$. We center and standardize each feature as
follows,
\begin{equation}
 z_{qaj}=\operatorname{clip}_{[-12,12]}
 \left\{
 \frac{x_{qaj}-|C_q|^{-1}\sum_{b\in C_q}x_{qbj}}{\sigma_j}
 \right\},
 \label{eq:evidence-standardization}
\end{equation}
where $\sigma_j$ is the root mean square of the centered feature
on the training data, with equal weight given to each
conference and a minimum scale of $10^{-8} > 0$. We truncate
standardized values to the interval $[-12,12]$ to limit the
influence of extreme observations and retain the same scales
throughout evaluation. A detailed description of the features
is provided in \suppref{}.

\subsection{How much weight should each source of evidence receive?}

The usefulness of a particular feature may vary across conferences.
For example, shared technical vocabulary may narrow the search
considerably at a conference covering a broad range of research
topics, yet provide little information at a conference where
many researchers work on closely related problems.

To accommodate these differences, we use a hierarchical model
in which the four conferences share a common vector of feature
weights $\beta$, while each conference $v$ has its own adjustment
$\delta_v$. This allows us to learn from papers across all four
conferences while accounting for differences in how informative
each feature is within a particular conference.

Let $A_q$ denote the identity of the credited coauthor among the
100 candidate authors, $v_q$ the conference at which paper $q$
appeared, and $z_{qa}$ the vector of 235 standardized features
for candidate author $a$. We assign each candidate author a score
given by a weighted sum of these features and convert the scores
into probabilities using a conditional logit model,
\begin{equation}
 P_T(A_q=a\mid q,C_q,R_q,v_q)
 =\frac{\exp(s_{qa}/T)}
 {\sum_{b\in C_q}\exp(s_{qb}/T)},
 \qquad
 s_{qa}=(\beta+\delta_{v_q})^\top z_{qa}.
 \label{eq:combined-attribution}
\end{equation}
The temperature parameter $T>0$ controls how concentrated the
predicted probabilities are without changing the ranking of
the candidate authors.

We estimate the feature weights using 848 training papers
published in 2018. Given the relatively small number of training papers and the large number of features, we regularize both the
shared weights and the conference-specific adjustments. In
particular, we impose independent Gaussian priors,
\begin{equation}
 \beta\sim\mathcal N(0,\lambda^{-1}I),\qquad
 \delta_v\sim\mathcal N(0,\lambda_\delta^{-1}I).
 \label{eq:evidence-priors}
\end{equation}
The second prior shrinks the conference-specific weights toward
the shared weights, limiting the extent to which the model can
adapt to patterns observed at any one conference.

Let $\mathcal D_{\mathrm{dev}}$ denote the development set,
$a_q$ the credited coauthor on the list for paper $q$, and $n_v$
the number of development papers from conference $v$. We assign
each paper a weight $w_q=1/(4n_{v_q})$, so that each conference
contributes one quarter of the total weight regardless of the
number of papers it contains.

We fit the model at $T=1$ by solving
\begin{equation}
\begin{aligned}
 \min_{\beta,\{\delta_v\}}\quad
 &-\sum_{q\in\mathcal D_{\mathrm{dev}}}
 w_q\log P_1(A_q=a_q\mid q,C_q,R_q,v_q)\\
 &+\frac{\lambda}{2}\|\beta\|_2^2
 +\frac{\lambda_\delta}{2}\sum_v\|\delta_v\|_2^2.
\end{aligned}
 \label{eq:attribution-fitting}
\end{equation}
The first term rewards the model for assigning high probability
to the credited coauthor. The remaining terms penalize large
feature weights and large departures from the shared weights,
respectively. This estimator also admits a generalized Bayesian
interpretation as the mode of a posterior constructed from a
weighted likelihood.

For fixed features and positive regularization parameters, the objective is strictly convex and has a unique minimizer. We use the resulting point estimates for prediction. We tuned the hyperparameters using cross-validation on the training data, obtaining $\lambda=0.1$, $\lambda_\delta=10$, and $T=1.0775$. The model uses conference identity but excludes publication year, author names, and paper identifiers. We use the same fitted weights throughout the evaluation period.

\subsection{How much does combining sources of evidence improve identification?}

We evaluated all methods in Table~\ref{tab:alternative} on the
same 22,485 papers. For each paper, every method received the
same list of 100 candidate authors and the same two reference
papers per researcher. Further comparisons are available in the supplementary material.

\begin{table}[!htbp]
\centering
\caption{\textbf{Probability of identifying a credited coauthor
on the first guess among 100 candidate authors.}
Each conference column reports the percentage of papers for which
the model ranked the credited coauthor first. The mean gives
each of the four conferences equal weight. All methods are
evaluated on the same 22,485 papers. The highest accuracy in
each column is shown in bold. See
\suppref{}}
\label{tab:alternative}
\small
\setlength{\tabcolsep}{3pt}
\resizebox{\linewidth}{!}{%
\begin{tabular}{@{}p{.46\linewidth}rrrrr@{}}
\toprule
Model & ACL & ICLR & ICML & NeurIPS & Mean\\
\midrule
Pooled word model \citep{puig2016unified}
& 7.0\% & 10.4\% & 11.9\% & 12.8\% & 10.5\%\\
CP2D \citep{tani2024inference}
& 7.5\% & 9.9\% & 12.7\% & 12.2\% & 10.6\%\\
SPECTER2 \citep{singh2023scirepeval}
& 5.0\% & 9.6\% & 9.6\% & 10.3\% & 8.7\%\\
LUAR \citep{rivera2021learning}
& 3.7\% & 4.5\% & 4.2\% & 4.8\% & 4.3\%\\
PSDA (SPECTER2)
\citep{brummer2022probabilistic,singh2023scirepeval}
& 5.7\% & 8.7\% & 9.7\% & 10.6\% & 8.7\%\\
\midrule
Combined model (ours)
& \textbf{8.2\%} & \textbf{12.2\%} & \textbf{14.3\%}
& \textbf{14.9\%} & \textbf{12.4\%}\\
\midrule
Uniform guessing
& 1.0\% & 1.0\% & 1.0\% & 1.0\% & 1.0\%\\
\bottomrule
\end{tabular}}
\end{table}

Our combined Bayesian model achieved the highest accuracy among the methods in \cref{tab:alternative} at each of
the four conferences. Averaging across conferences, it identified the credited coauthor on the first guess in 12.4\% of searches, compared with 10.6\% for CP2D and 10.5\% for the pooled word model. These
results are preliminary. We expect that increasing the amount of training data may improve identification accuracy and plan to
investigate this in the next version of the paper.

The improvement was more pronounced when we allowed ten guesses. The combined model placed the credited coauthor among the ten
highest-ranked researchers in 42.0\% of searches, compared with 33.9\% for CP2D. This represents an improvement of 8.1 percentage points, or approximately 24\% relative to CP2D. 
(\suppref{}).

We also compared our model with two versions of
HALvest-Contrastive on the 2,585 ACL papers, using the authors' implementations and released checkpoints \citep{kulumba2026halvest}. The combined model achieved an accuracy of 8.16\% on the first guess and 32.88\% within ten
guesses. For HALvest-Contrastive, first-guess and top-ten accuracy were 3.40\% and 20.66\% with mean pooling
and 3.83\% and 17.60\% with whole-word interaction, respectively (\suppref{}).

\paragraph{How much does knowing more about each author help?} 
An identification accuracy of 12.4\% may appear awkwardly low, even if it is more than twelve times that of random guessing. How much better could we do if we knew more about each candidate author? In a follow-up experiment on the same 22,485 papers and candidate lists, we allowed our model to use each researcher's publication count and all available publications from the same and preceding two conference editions. First-guess accuracy increased to 33.2\%, and accuracy within ten guesses reached 68.8\%. See the \suppref{} for details. Recall that the results in \cref{tab:alternative} and the preceding comparisons are obtained under a deliberately simple experimental setting in which each candidate author is represented by two reference papers.

The contrast with the Reuters experiment in Section~\ref{sec:reuters} is instructive. There, a separate
combination of features identified the reporter on the first
guess for 86.8\% of 2,500 stories. Each reporter was represented
by 50 reference stories, and each story carried a single byline.

\subsection{Identification accuracy over time}

Having established that the combined model improves identification
accuracy over the methods in Table~\ref{tab:alternative}, we
return to our main question. Does the model identify authors
of recent papers as often as it identifies authors of earlier
papers?

We compare the periods 2019--2022 and 2024--2025 using the same
weighting procedure as in the preceding analysis. First-guess accuracy of our model fell from 15.36\% in 2019--2022 to 10.63\% in 2024--2025, a decline of 4.73 percentage points (simultaneous 95\% confidence interval $[1.12,8.33]$,
adjusted $p=.0027$). With ten guesses, accuracy fell from 48.15\% to 37.82\%, a decline of 10.33 percentage points
(simultaneous 95\% confidence interval $[4.96,15.70]$, adjusted $p<.001$). Details are provided in
\suppref{}.

One consideration in interpreting these results is that our model learns how to combine the different sources of evidence
from papers published in 2018. Although the reference papers change with each conference edition, the weights assigned to the features remain fixed. If the relationship between these features and authorship changes over time, weights learned in 2018 may become less effective at identifying authors of more
recent papers. Nevertheless, the decline extends to a model that achieves higher identification accuracy across all four conferences. 

\section{Discussion: What writing reveals about its author}
\label{sec:discussion}

Writing continues to reveal its authors, but the clues have become harder to recover in the scientific papers we studied.
Simple word counts identify Reuters reporters from 20-30 years ago with high
accuracy, while several sophisticated methods identify credited coauthors less often in recent conference papers. We found that scientific authors have become harder to identify from their writing over time. This decline appears across several
conferences and identification methods and, the longer NeurIPS
record places these findings in historical context: recognition
had already weakened before the public release of ChatGPT.

What, then, does successful identification reveal? A model may recognize a writer's habits, a researcher's recurring
interests, or vocabulary shared by a team. These sources of information overlap in scientific writing, where the people
credited with a paper need not have drafted the same passages. Changes in collaboration can therefore make individual authors
harder to recognize without making their writing styles
identical. Likewise, lower accuracy does not by itself show that all identifying information has disappeared. Combining lexical and semantic evidence improved recognition.

Recognition also depends on the alternatives considered.
A useful parallel comes from \citet{lin2026revisiting}, who studies whether an encrypted passage uniquely identifies its original text within six known novels. Discussing that
experiment, \citet{gelman2026substitution} questions how much
restricting the search to a known collection contributes to
identification. The corresponding lesson for authorship is that a passage is distinctive relative to other possible
authors. Holding the candidate count fixed makes our historical comparisons more informative, but the identities and similarities of those candidates still matter.

The decline was not uniform across researchers and settings.
Researchers with longer publication histories showed smaller
estimated declines. Recognition also remained more stable in some editorial settings. These findings suggest that
changes in author recognition depend on the context in which writing is produced and compared, rather than following a single trajectory across all writers
(\suppref{S6a-S7a}).

Shared editing tools offer one mechanism through which
identifying clues can weaken. A simple mathematical observation helps explain
why. If two authors' texts follow distributions $P$ and $Q$ \footnote{Léon Bottou has recently questioned whether it is meaningful to speak of a probability distribution over natural language. Independent evidence in support of this view can be
found in \citet{lin2026revisiting}.}, the best possible classification accuracy under equal prior
probabilities is
\[
  \frac{1+\|P-Q\|_{\mathrm{TV}}}{2}.
\]
Applying the same editing rule $K$, using only the text,
cannot increase their statistical separation:
\[
  \|PK-QK\|_{\mathrm{TV}}
  \leq \|P-Q\|_{\mathrm{TV}}.
\]
A shared editing process can thus make authors harder to
distinguish even when it preserves their intended meaning. This mechanism is hardly unique to AI. Long before the advent of LLMs, researchers relied on translators, professional editors, and colleagues to help revise their manuscripts, potentially weakening some of the same identifying clues.

One direction for future research is to examine how authors respond to editorial suggestions from both humans and LLMs. By comparing original drafts, suggested revisions, and the changes authors ultimately accept, we could learn which editing decisions make authors harder to identify. A more practical approach might be to follow researchers' writing on their personal websites and blogs over time, where they may write more independently and with less editorial intervention. Comparing these trends with those in their
scientific publications could help answer a broader question.
When we recognize a researcher from their writing, how much
do we recognize from how they write, and how much from what
they write about?

\paragraph{Data, code, and supplementary material.}
The online supplement provides additional methodological
details, statistical analyses, robustness checks, and
experimental results. The supplementary material and
replication code are publicly available at \href{https://github.com/Odysseus11111/fading-authorship-signals}{GitHub}.

\section*{Acknowledgments}
As much as the authors enjoy writing by hand, this paper inevitably benefited from assistance from chatbots. We would wager that no authorship attribution algorithm could have guessed that we wrote a paper like this.

\bibliographystyle{apalike}
\bibliography{references}

\end{document}